\documentclass{article}
\usepackage{spconf,amsmath,amsfonts,graphicx,hyperref}

\title{On the Role of Model Robustness in CLIP-Based Generation}
\name{Mika Yagoda, Raja Giryes}
\address{Tel Aviv University}
\begin{document}
%
\maketitle
\begin{abstract}
We conduct an in-depth study into the generative capabilities of CLIP, specifically exploring the extent to which text-guided image generation can be achieved without relying on complex, pre-trained diffusion models. Our framework utilizes a Deep Image Prior (DIP) network, optimized intensively via CLIP to align with a target text within its embedding space. The core objective is to thoroughly understand the inherent limits of this CLIP-centric approach, where CLIP's guidance is the primary driver of generation. We first establish that robust CLIP models (e.g., TeCoA, Interpretability) are fundamentally superior, consistently producing semantically meaningful and visually coherent images, whereas non-robust models yield blurry, weakly aligned outputs. Building on this, we systematically investigate how various strategies—including random cropping, diverse data augmentations, the combination of multiple robust CLIP embeddings, and a novel gradual generation technique—further enhance the quality and fidelity of generated images. Our findings not only explore the boundaries of CLIP's direct generative potential in a training-free setup but also critically identify which intrinsic properties of CLIP, particularly adversarial robustness and its interaction with augmentation strategies, are most crucial for effective image synthesis. This work provides key insights on the intrinsic capabilities of CLIP for image generation.
\end{abstract}
\section{Introduction}
\label{sec:intro}
Text-driven image generation has advanced significantly, largely due to powerful vision-language models (VLMs) like CLIP \cite{radford2021learning}, which embed images and text into a shared semantic space. These models enable impressive semantic alignment in generated images \cite{ramesh2022hierarchical, nichol2021glide}.

While much research has focused on leveraging CLIP to guide pre-trained generative models (e.g., GANs or diffusion models), less attention has been paid to the inherent generative power of CLIP itself, particularly how its intrinsic properties, such as adversarial robustness, influence generation outcomes. Crucially, the extent to which we can achieve high-quality generation solely through intensive CLIP guidance, without complex diffusion-based architectures, remains an underexplored frontier. Untrained networks like Deep Image Prior (DIP) \cite{ulyanov2018deep} offer a training-free alternative for this exploration.

This work empirically studies CLIP-guided image generation using an untrained DIP network. Our primary goal is to probe the limits of CLIP's generative abilities, pushing how far we can go with a CLIP-intensive approach. We systematically examine the impact of robust versus non-robust CLIP models on image quality and semantic coherence, highlighting how CLIP's robustness directly contributes to generation. We also evaluate the effects of data augmentations, random cropping, gradual generation, and prompt design.

Our extensive experiments reveal several key insights: robust CLIP models consistently produce more semantically meaningful and visually clearer images, demonstrating the significant role of CLIP's robustness in generation. Augmentations and random crops markedly improve quality, benefiting robust models most. Gradual generation further enhances robust model outputs. Additionally, combining multiple robust models yields superior results, and prompt formulation critically affects the final output. These findings provide valuable guidance for practitioners aiming to harness CLIP-guided generation in lightweight or interpretable settings, and highlight the remarkable capabilities achievable by fully leveraging CLIP, even without diffusion models.

\begin{figure*}[t]
    \centering
    \includegraphics[width=\linewidth]{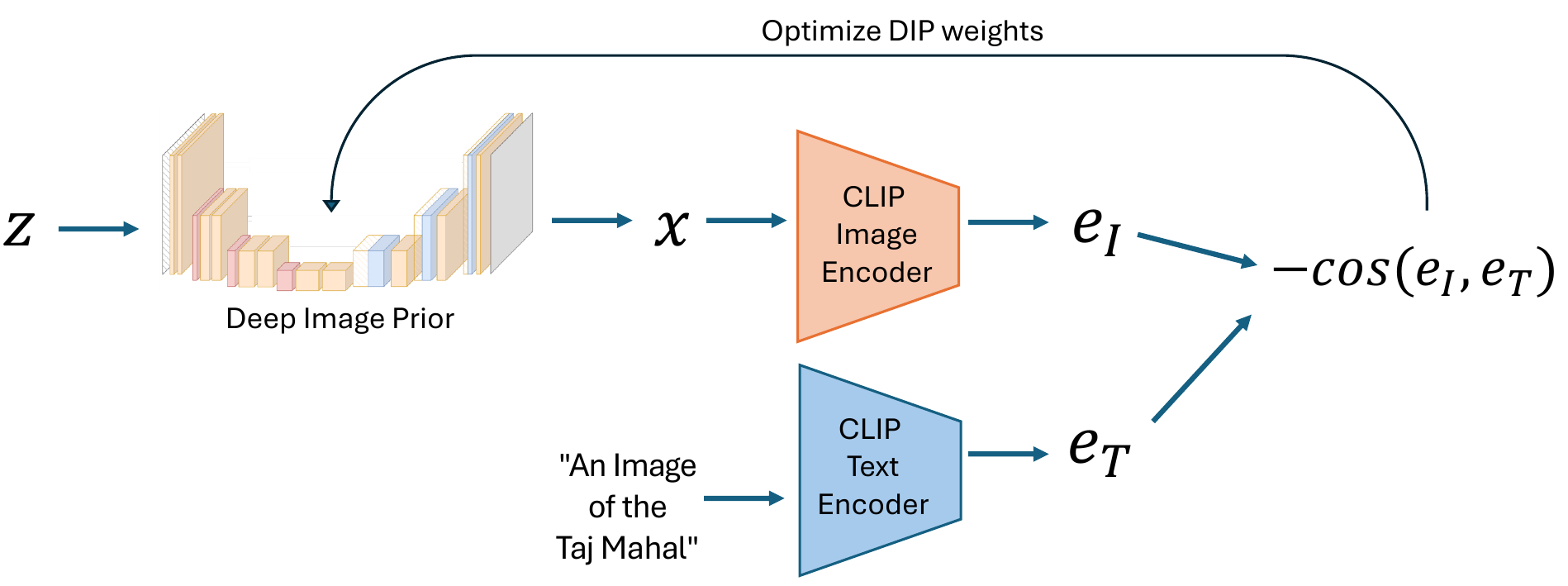}  
    \caption{The generation pipeline we use for image generation using Deep Image Prior and CLIP.}
    \label{fig:pipeline}
\end{figure*}

The contributions of this paper may be summarized as:
\begin{itemize}
\item We systematically investigate the generative capabilities of CLIP in a lightweight, diffusion-free setup using Deep Image Prior, defining the practical limits of this CLIP-intensive approach.
\item We show that adversarial robustness in CLIP models is a critical factor for generating semantically meaningful and visually coherent images, showing a clear distinction between robust and non-robust variants.
\item We explore and validate several techniques—including augmented cropping, gradual generation, and combining multiple robust CLIP embeddings—that significantly enhance image quality and semantic alignment within this framework.
\item We provide insights into the crucial role of prompt formulation and introduce a method for negative prompt loss to mitigate unwanted features, further refining CLIP-guided generation.
\end{itemize}

\section{Background}
\label{sec:format}
CLIP \cite{radford2021learning} enabled joint visual-text embeddings and formed the basis for text-guided image synthesis. CLIPDraw \cite{frans2022clipdraw} optimizes vector strokes, VQGAN-CLIP \cite{crowson2022vqgan} optimizes VQGAN latent space, and StyleCLIP \cite{patashnik2021styleclip} edits StyleGAN codes via text. State-of-the-art diffusion models like DALL-E 2 \cite{ramesh2022hierarchical} and GLIDE \cite{nichol2021glide} achieve realism using CLIP guidance but demand extensive pretraining and complex sampling. Unlike the above that use pretraining, our work explores how far CLIP guidance alone can take us by optimizing an untrained DIP network \cite{ulyanov2018deep}. This pretraining-free setup allows us to isolate and study the role of CLIP in generation.

Recent work shows that standard networks often rely on non-robust, imperceptible features \cite{ilyas2019adversarial}, while robust models utilize features aligned with human perception. This motivates their use in generative and interpretability tasks \cite{santurkar2019image}. We specifically investigate how robust versus non-robust CLIP models affect image quality, semantic alignment, and visual interpretability within our DIP-based framework, pushing the limits of CLIP's direct generative power.

We focus on robust CLIP models achieved by fine-tuning the image encoder against input perturbations. Specifically, we use TeCoA \cite{mao2022understanding} and Interpretability \cite{gong2025boosting}. We also examined models from \cite{croce2025adversarially}, but they did not work well.

TeCoA (Text-guided Contrastive Adversarial) \cite{mao2022understanding} employs supervised adversarial training to align adversarial image embeddings with corresponding text embeddings using a contrastive objective. The image encoder of a pre-trained CLIP-B/32 model is fine-tuned with the loss:
$$
\mathcal{L}_{\text{TeCoA}}(f, x, y) = \max_{\|\delta\|_\infty \leq \epsilon} -\log \left( \frac{e^{f_y(x+\delta)}}{\sum_{k=1}^K e^{f_k(x+\delta)}} \right),
$$
where $(x, y)$ are ImageNet image-label pairs, and $f_k(x) = \cos\left( \phi(x), \psi(t_k) \right)$ is the cosine similarity between image embedding $\phi(x)$ and text embedding $\psi(t_k)$ for class $k$. 

"Interpretability" \cite{gong2025boosting} proposes unsupervised adversarial fine-tuning (AFT) with norm-regularization to enhance CLIP's visual interpretability. It fine-tuned CLIP ViT-B/16 on ImageNet. The optimization objective minimized the L2-distance between perturbed and original image embeddings:
\[
\max_{\delta_{\mathbf{x}}} \frac{1}{2} \left\|\mathbb{E}_{\mathbf{z} \sim \mathcal{N}(0, \sigma^2 \mathbb{I})} \left[ f_\theta(\mathbf{x} + \mathbf{z} + \delta_{\mathbf{x}}) \right] - I_{\mathbf{x}} \right\|^2 - h(\delta_{\mathbf{x}}).
\]
$\mathbf{x}$ and $I_{\mathbf{x}}$ are the input image and its normalized embedding, $f_\theta$ is an encoder and $h$ penalizes imperceptible perturbations. 

\section{Exploring DIP based Generation}
To generate images guided by text, we employ a CLIP-based optimization pipeline built upon DIP  that uses a randomly parameterized U-Net fed with a fixed input noise tensor. It is inspired by a \href{https://colab.research.google.com/drive/1_oqIK8A67EgtJDdfsuJojc5ukNzirdle}{Google Colab Notebook}. The target text prompt is embedded via a pretrained CLIP model to obtain a reference text embedding. Iteratively, the U-Net's output image is optionally subjected to random spatial cutouts and augmentations, then passed through the CLIP image encoder. The optimization minimizes the distance between the image and text embeddings in the CLIP feature space, updating the U-Net's weights. The final output is the converged image from the network. This pipeline, shown in Figure~\ref{fig:pipeline}, highlights our intensive reliance on CLIP for generation.

Due to space constraints, the results in the paper are representative of the general trend. More examples appear in https://yagodamika.github.io/Robust-Clip-Based-Generation/

\subsection{DIP and CLIP-Based Generation}
\begin{figure}[t]
\centering
\begin{tabular}{c c c c}
    \textbf{ViT-B/16} & \textbf{ViT-B/32} & \textbf{TeCoA} & 
    \textbf{Interpretability} \\
    \includegraphics[width=0.19\linewidth]{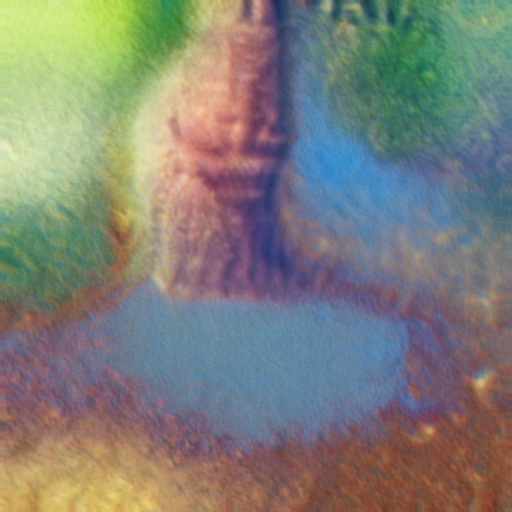} &
    \includegraphics[width=0.19\linewidth]{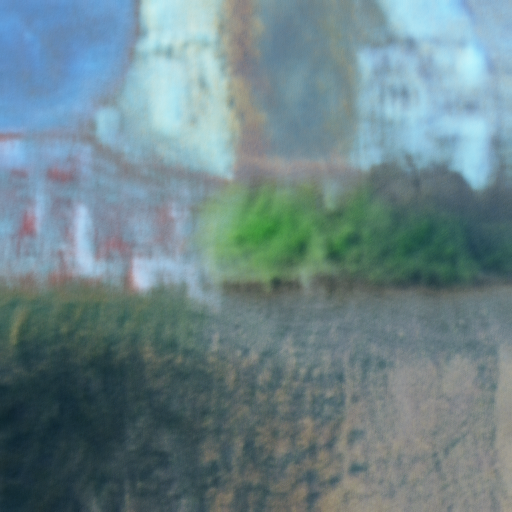} &
    \includegraphics[width=0.19\linewidth]{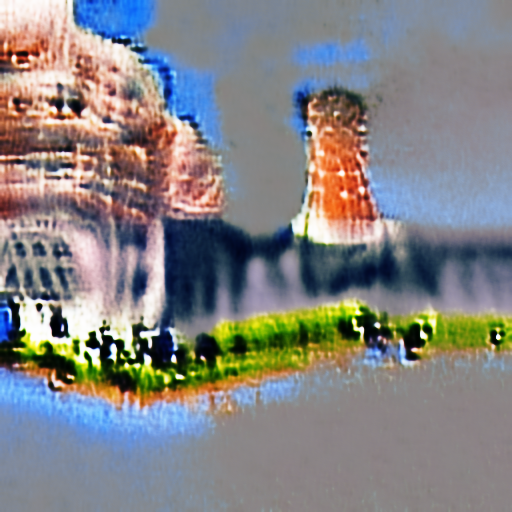} &
    \includegraphics[width=0.19\linewidth]{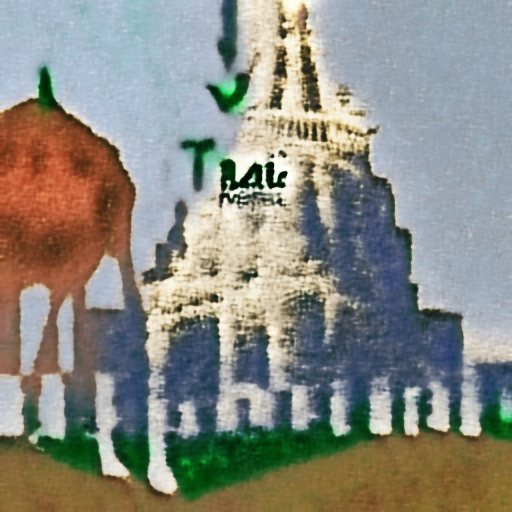} \\
        \includegraphics[width=0.19\linewidth]{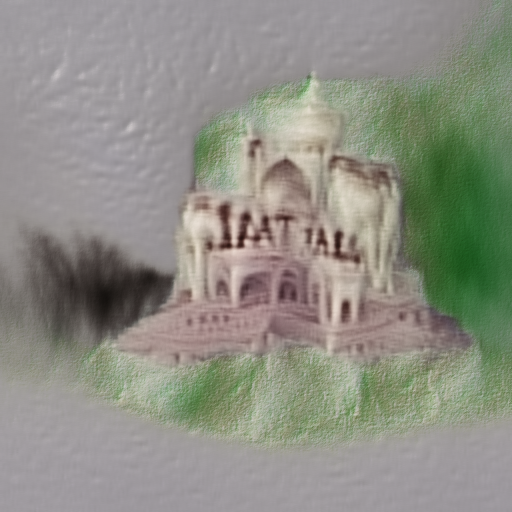} &
    \includegraphics[width=0.19\linewidth]{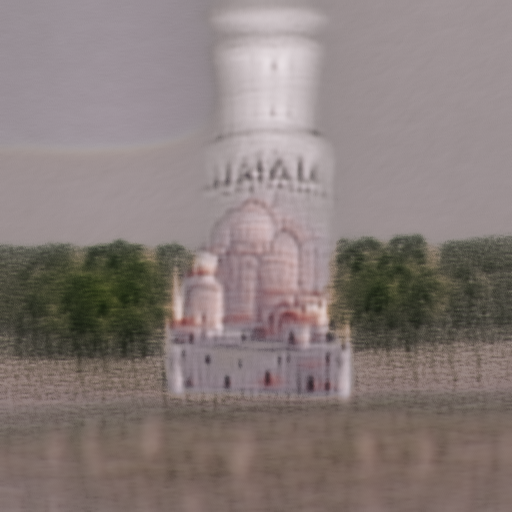} &
    \includegraphics[width=0.19\linewidth]{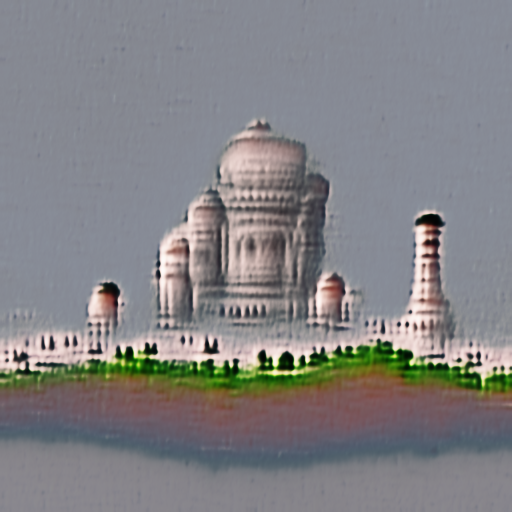} &
    \includegraphics[width=0.19\linewidth]{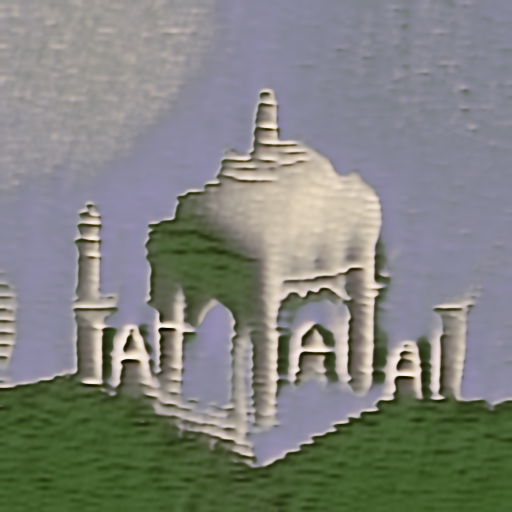} \\
\end{tabular}
\caption{Generated images with the prompt "A realistic image of the Taj Mahal", using different CLIP models. Robust variants show improved semantic alignment. Top: no augmentations. Bottom: with crops and augmentations.}
\label{fig:dip_clip_results_2}
\end{figure}

We first evaluate the baseline pipeline to show the effect of CLIP model robustness on image quality. 
We first evaluate the baseline pipeline to show the effect of CFigure~\ref{fig:dip_clip_results_2} (top) exhibits that robust models (TeCoA and Interpretability) produce images with notably clearer and more coherent alignment to the text prompt. Non-robust CLIP models (ViT-B/16 and ViT-B/32) yield blurry, poorly structured outputs, often failing to capture the prompt's essence and showing minimal semantic alignment. This strongly suggests that CLIP's intrinsic robustness is critical for effective direct generation.

\begin{figure}[t]
  \centering
  \setlength{\tabcolsep}{2pt}   
  \renewcommand{\arraystretch}{1.0} 
  \begin{tabular}{lcccc}  
    & \multicolumn{4}{c}{\textbf{Steps} $\rightarrow$} \\[-0.5ex]
    \textbf{Model $\downarrow$} & \textbf{2} & \textbf{10} & \textbf{25} & \textbf{100} \\
    ViT-B/16 &
      \includegraphics[width=0.17\columnwidth]{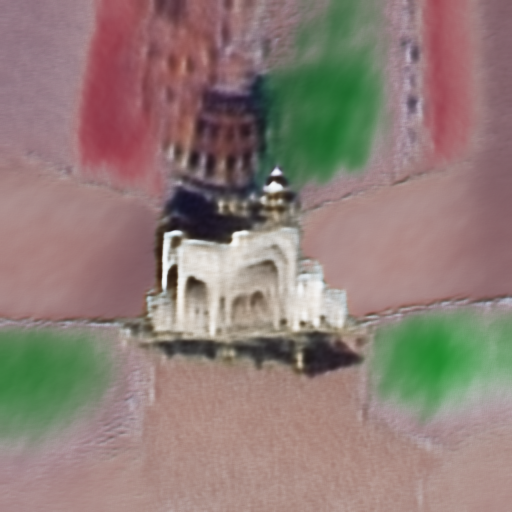} &
      \includegraphics[width=0.17\columnwidth]{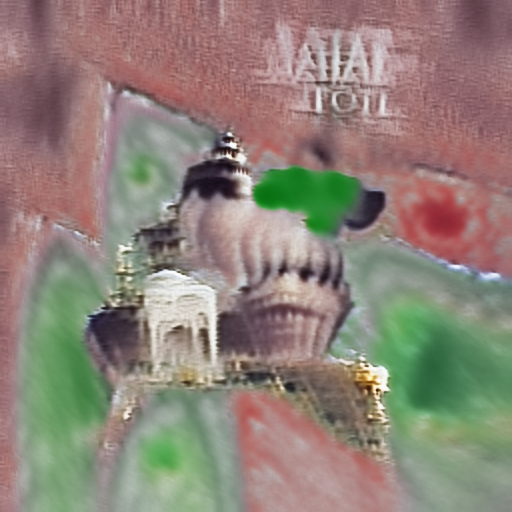} &
      \includegraphics[width=0.17\columnwidth]{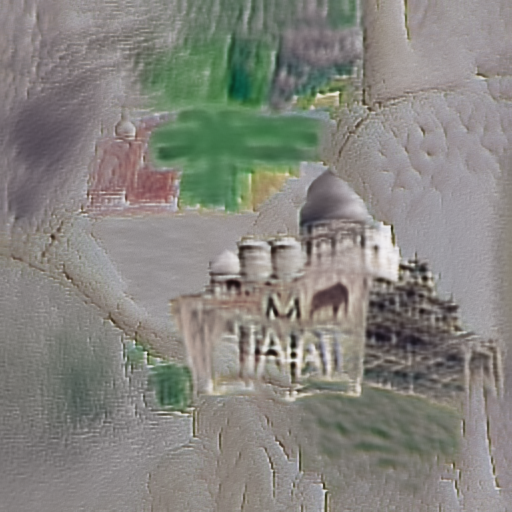} &
      \includegraphics[width=0.17\columnwidth]{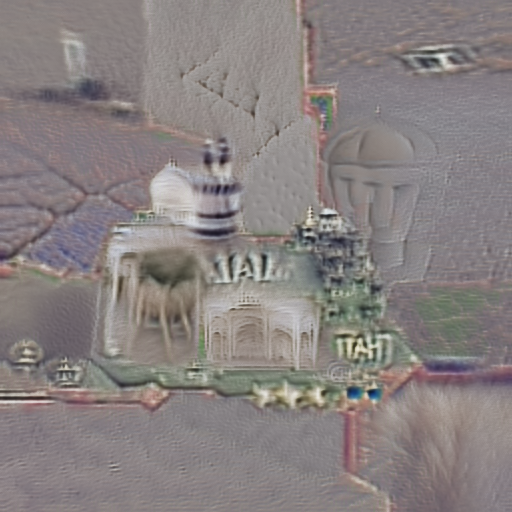} \\
    ViT-B/32 &
      \includegraphics[width=0.17\columnwidth]{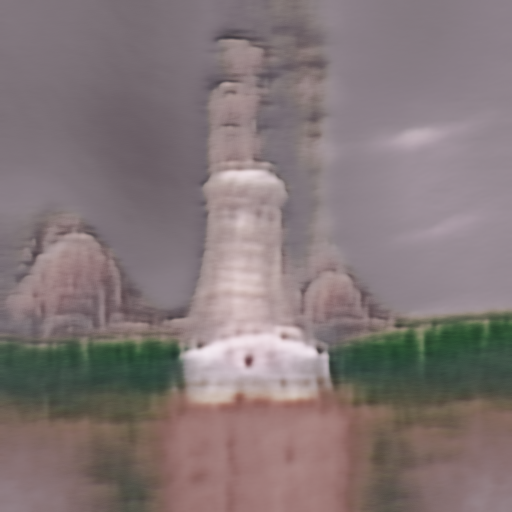} &
      \includegraphics[width=0.17\columnwidth]{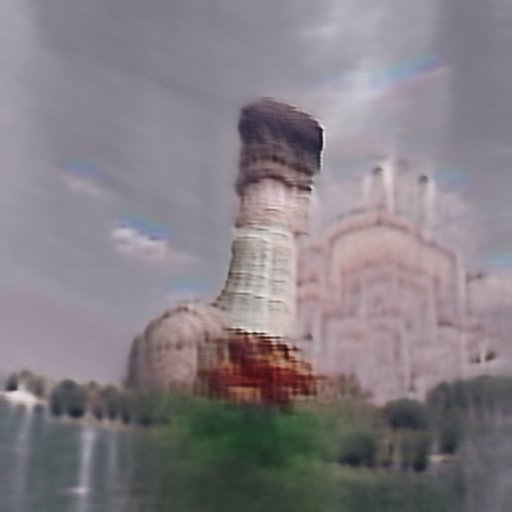} &
      \includegraphics[width=0.17\columnwidth]{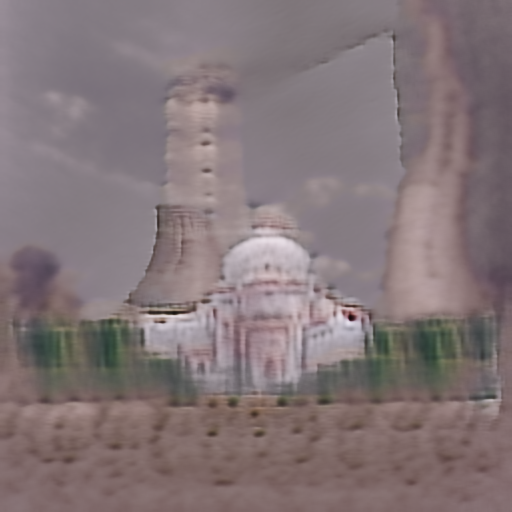} &
      \includegraphics[width=0.17\columnwidth]{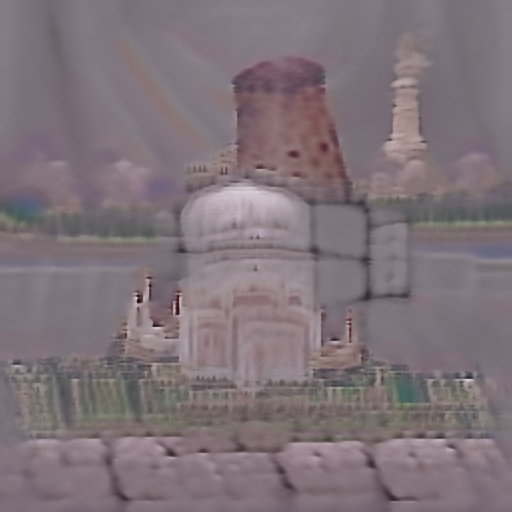} \\
    TeCoA &
      \includegraphics[width=0.17\columnwidth]{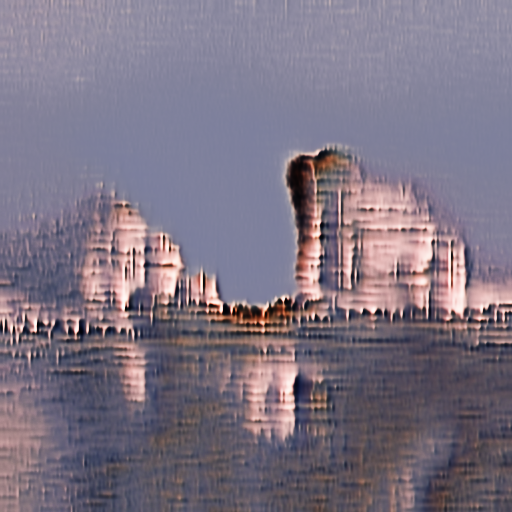} &  
      \includegraphics[width=0.17\columnwidth]{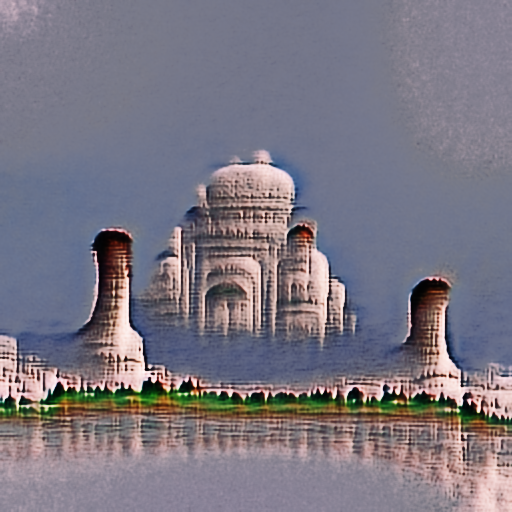} &
      \includegraphics[width=0.17\columnwidth]{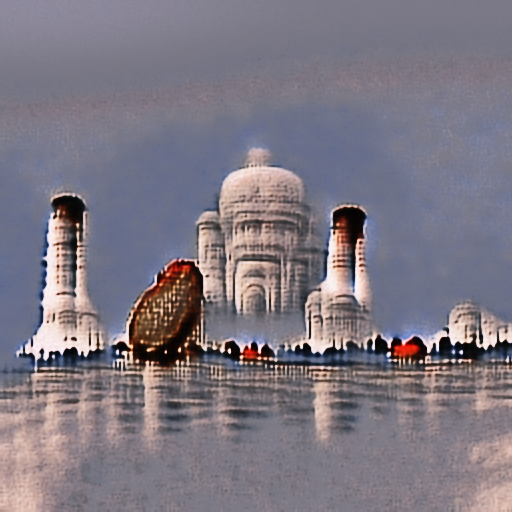} &
      \includegraphics[width=0.17\columnwidth]{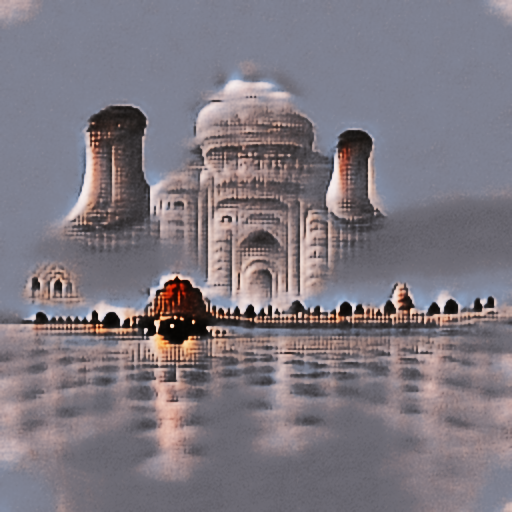} \\
    Interpretability &
      \includegraphics[width=0.17\columnwidth]{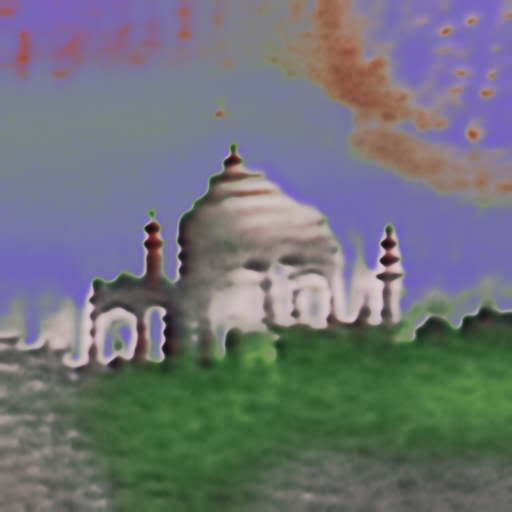} &
      \includegraphics[width=0.17\columnwidth]{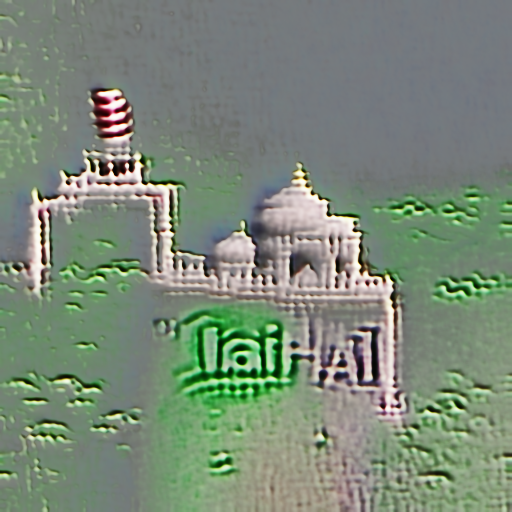} &
      \includegraphics[width=0.17\columnwidth]{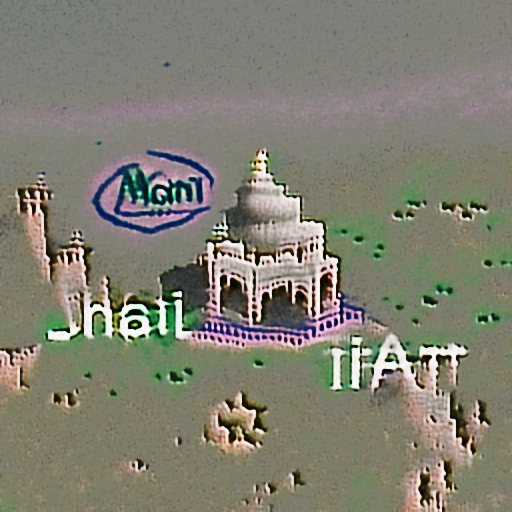} &
      \includegraphics[width=0.17\columnwidth]{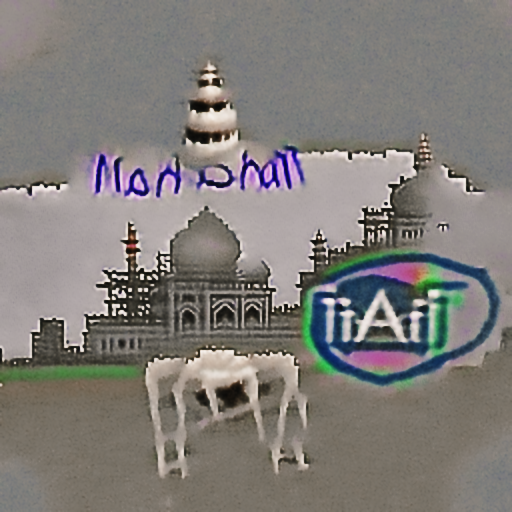} \\
  \end{tabular}
  \caption{Gradual generation results ($\sigma=0.1$) for generation steps 2, 10, 25, 100 using different CLIP variants.}
  \label{fig:gradual_std01}
\end{figure}

\begin{figure}[t]
  \centering
  \setlength{\tabcolsep}{2pt}  
  \renewcommand{\arraystretch}{1.0} 
  \begin{tabular}{lcccc}  
    & \multicolumn{4}{c}{\textbf{Steps} $\rightarrow$} \\[-0.5ex]
    \textbf{Model $\downarrow$} & \textbf{2} & \textbf{10} & \textbf{25} & \textbf{100} \\
    ViT-B/16 &
      \includegraphics[width=0.17\columnwidth]{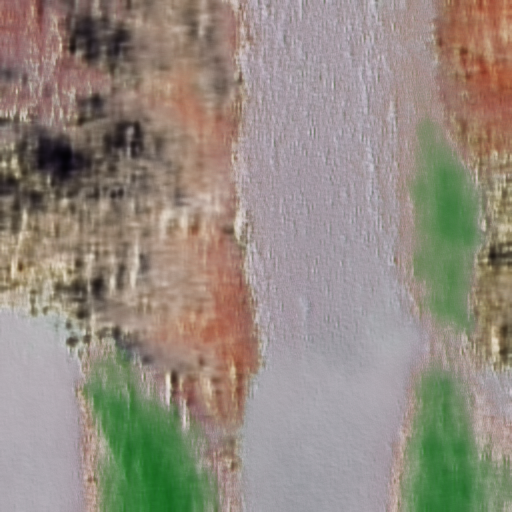} &
      \includegraphics[width=0.17\columnwidth]{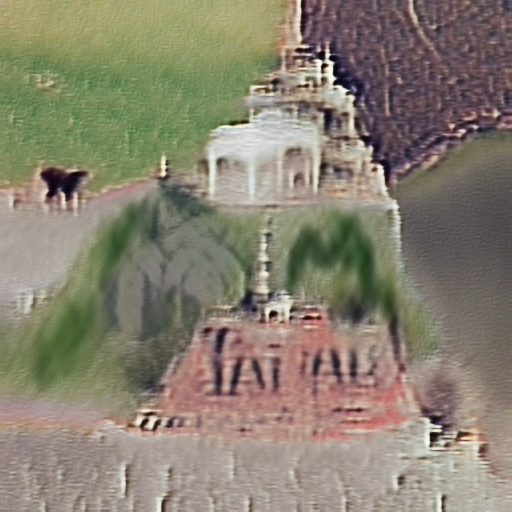} &
      \includegraphics[width=0.17\columnwidth]{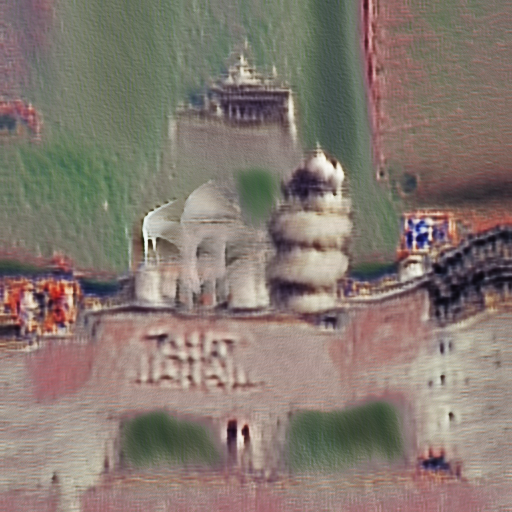} &
      \includegraphics[width=0.17\columnwidth]{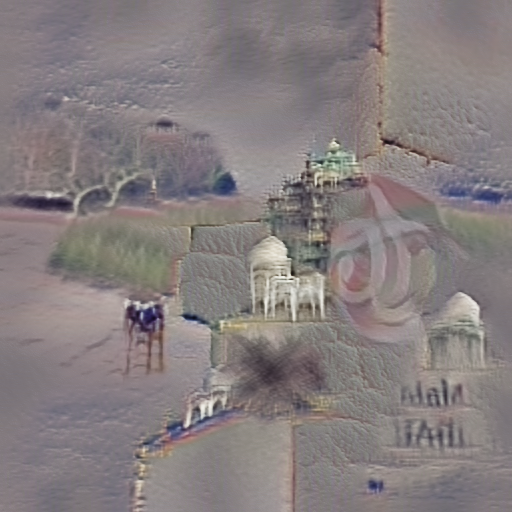} \\
    ViT-B/32 &
      \includegraphics[width=0.17\columnwidth]{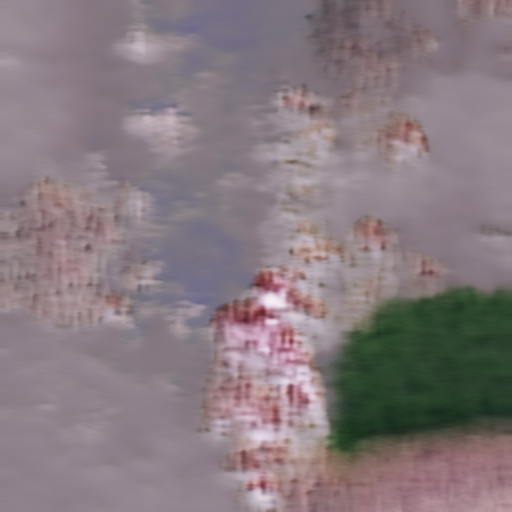} &
      \includegraphics[width=0.17\columnwidth]{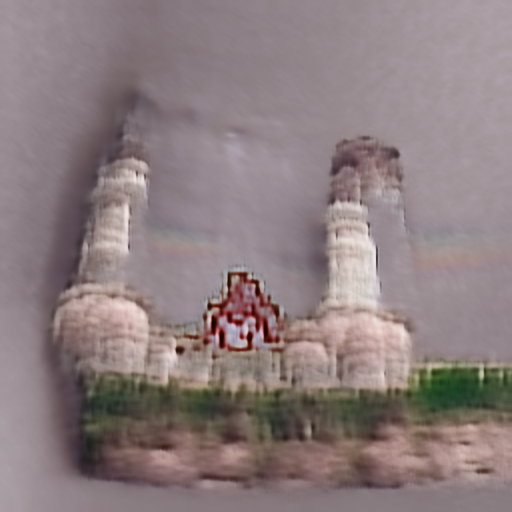} &
      \includegraphics[width=0.17\columnwidth]{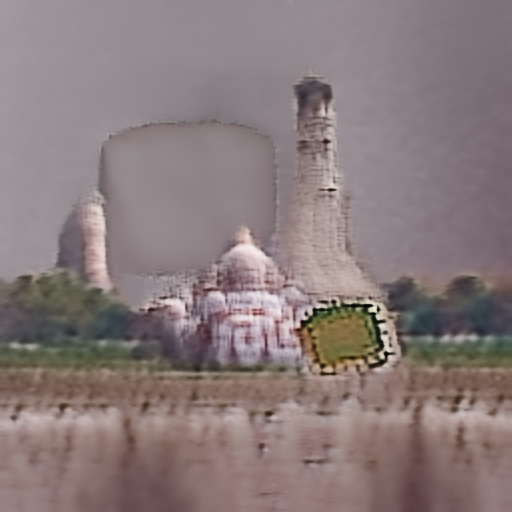} &
      \includegraphics[width=0.17\columnwidth]{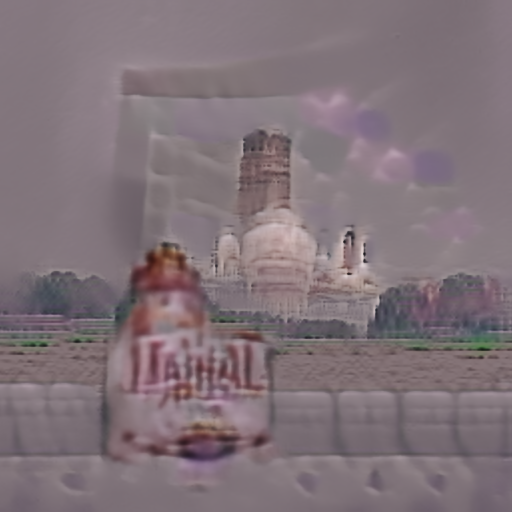} \\
    TeCoA &
      \includegraphics[width=0.17\columnwidth]{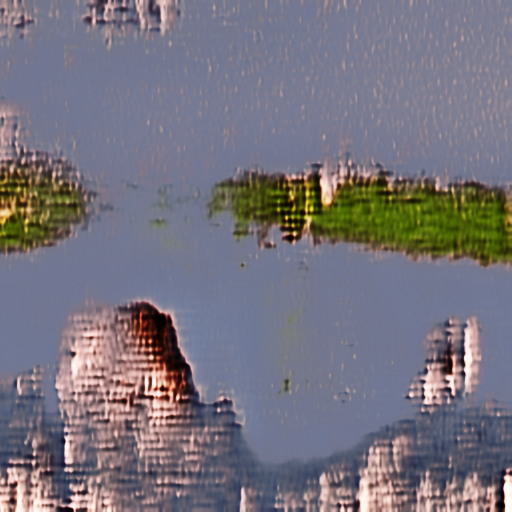} &
      \includegraphics[width=0.17\columnwidth]{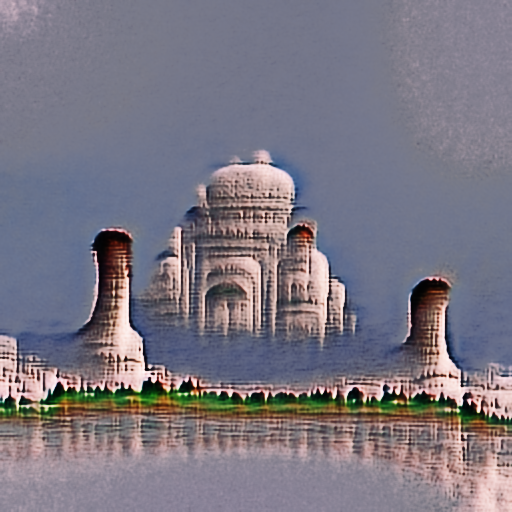} &
      \includegraphics[width=0.17\columnwidth]{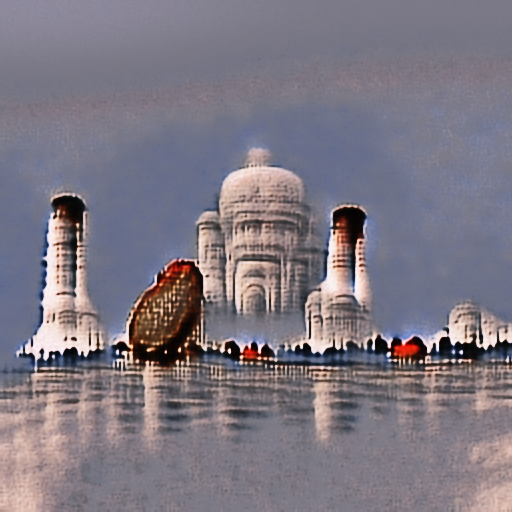} &
      \includegraphics[width=0.17\columnwidth]{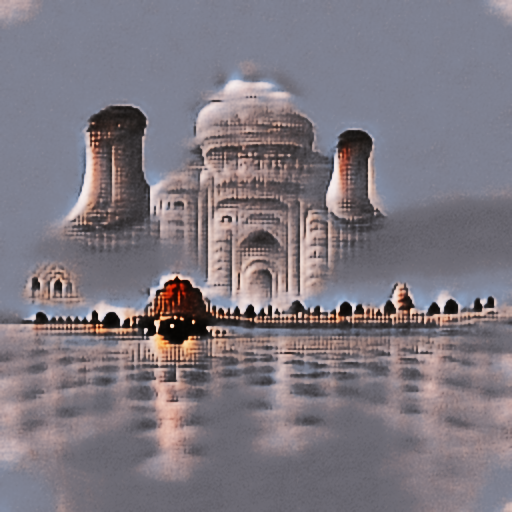} \\
    Interpretability &
      \includegraphics[width=0.17\columnwidth]{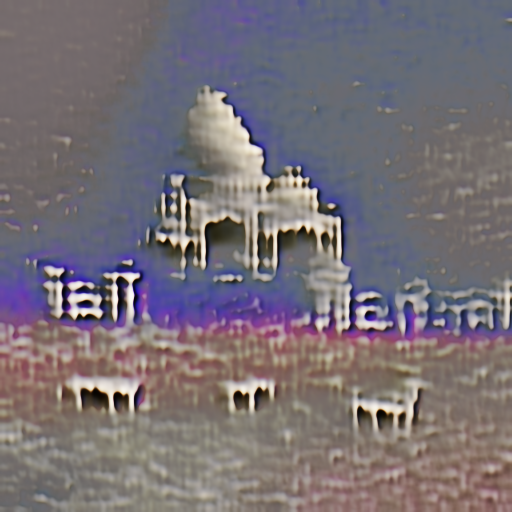} &
      \includegraphics[width=0.17\columnwidth]{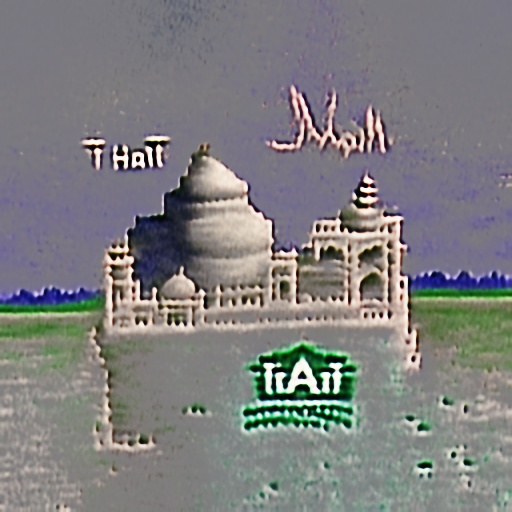} &
      \includegraphics[width=0.17\columnwidth]{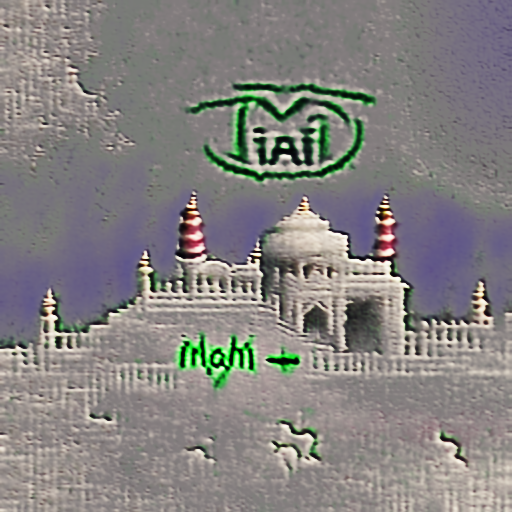} &
      \includegraphics[width=0.17\columnwidth]{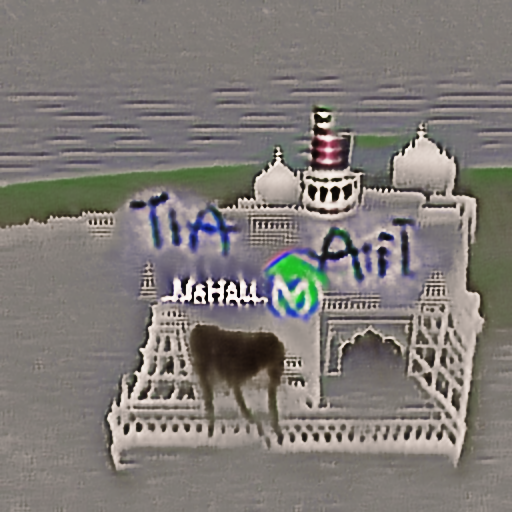} \\
  \end{tabular}
  \caption{Gradual generation results ($\sigma=0.3$).  
           for generation steps 2, 10, 25, 100 with different CLIP variants.}
  \label{fig:gradual_std03}
\end{figure}

\subsection{Augmented Crops}
To enhance generation within our CLIP-centric framework, we incorporate cropping and augmentations during optimization. Random crops are extracted from the U-Net output, and each is subjected to a sequence of random augmentations (affine transformations, perspective distortions, grayscale conversion, color jittering). Each augmented crop is then embedded into CLIP space, and the loss is the average distance between these image embeddings and the target text embedding. Figure~\ref{fig:dip_clip_results_2}(bottom) shows that it improves visual coherence and encourages semantic consistency across diverse transformations. Thus, cropping and augmentations are used in all next experiments.

\subsection{Gradual Generation}

We investigate "gradual generation," where the U-Net's input remains fixed for a block of $t$ iterations. After each block, the output image from the $t$-th iteration is fed back as the new input for the next $t$ iterations, repeated over multiple outer loops. The goal is to allow the network to progressively refine a stable input, guided by continuous CLIP feedback, rather than restarting from noise. Small Gaussian noise is added at the start of each outer iteration to prevent stagnation. 

Figure~\ref{fig:gradual_std01} and Figure~\ref{fig:gradual_std03} show the results with $\sigma=0.1$ and $\sigma=0.3$ respectively. Note the similarity between the two, which demonstrates the lack of sensitivity to the selection of $\sigma$.
The Interpretability model benefits most from this strategy, producing progressively clearer and more semantically aligned images. TeCoA shows limited improvement, and non-robust models remain blurry and unstructured, further emphasizing the importance of CLIP's robustness.

\subsection{Combining Robust Models}

\begin{figure}[t]  
  \centering
  \setlength{\tabcolsep}{1.5pt}   
  \renewcommand{\arraystretch}{1} 
  \scriptsize  

  \begin{tabular}{c c c c c}  
    & \multicolumn{4}{c}{\textbf{Steps} $\rightarrow$} \\
    \textbf{$\sigma$ $\downarrow$} & \textbf{2} & \textbf{10} & \textbf{25} & \textbf{100} \\

    \textbf{0.1} &
      \includegraphics[width=0.18\columnwidth]{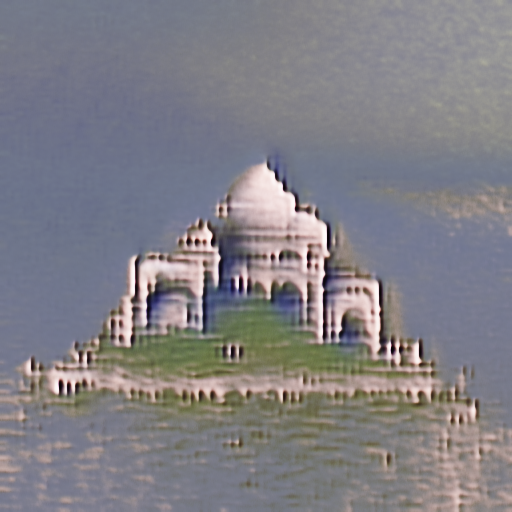} &
      \includegraphics[width=0.18\columnwidth]{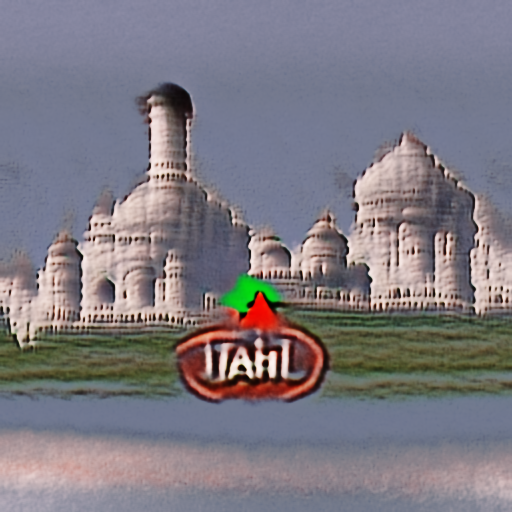} &
      \includegraphics[width=0.18\columnwidth]{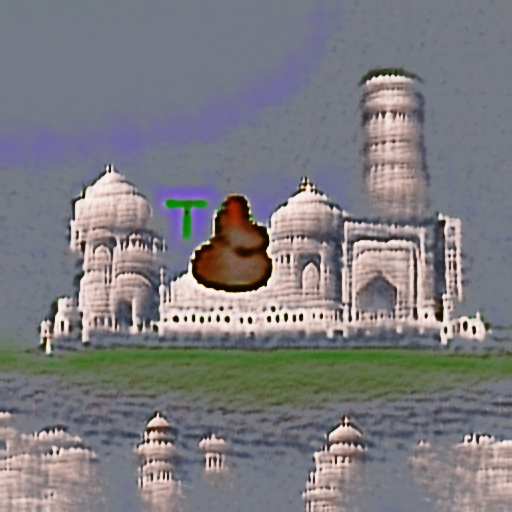} &
      \includegraphics[width=0.18\columnwidth]{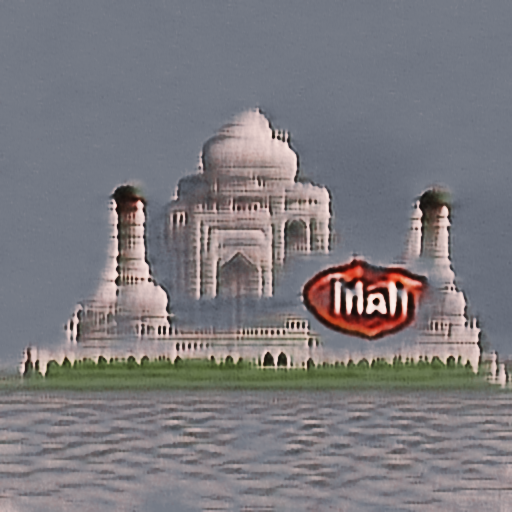} \\

    \textbf{0.3} &
      \includegraphics[width=0.18\columnwidth]{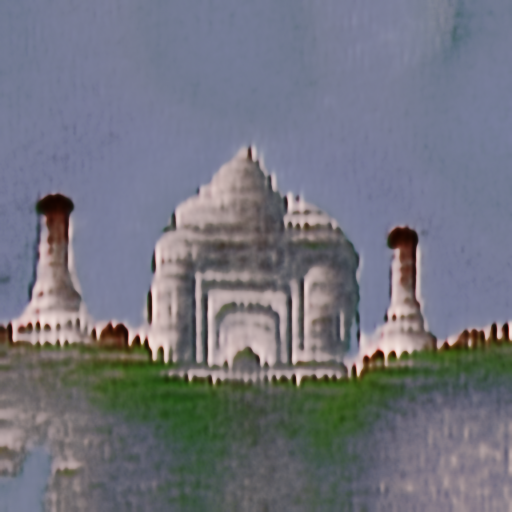} &
      \includegraphics[width=0.18\columnwidth]{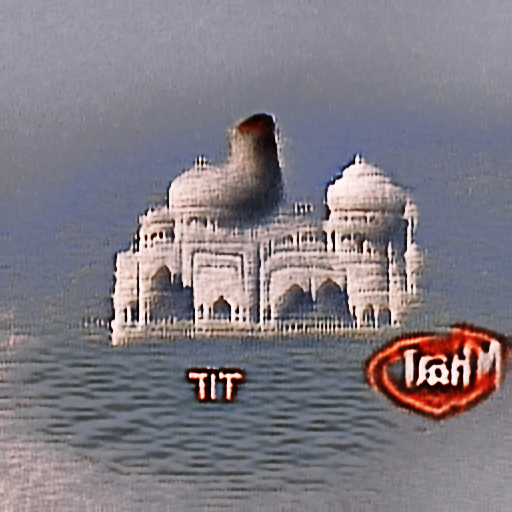} &
      \includegraphics[width=0.18\columnwidth]{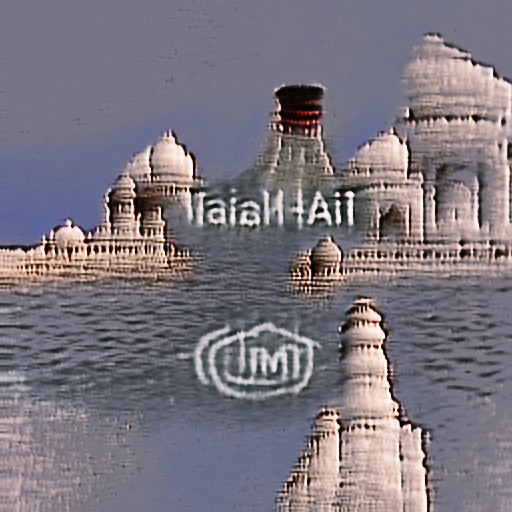} &
      \includegraphics[width=0.18\columnwidth]{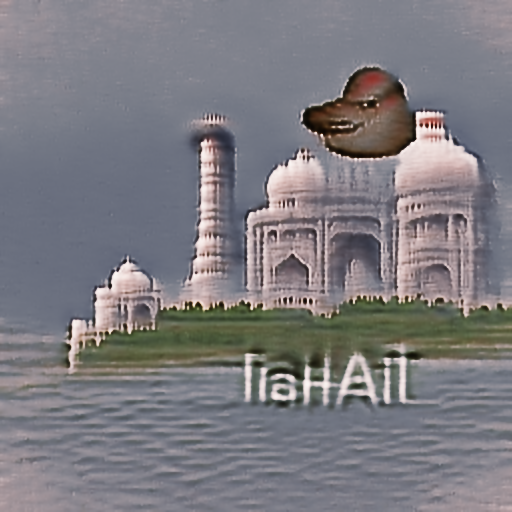} \\
  \end{tabular}

  \caption{Gradual generation results with both Interpretability and TeCoA models, showing steps 2, 10, 25, and 100.}
  \label{fig:two_model}
\end{figure}

We also explore combining two robust CLIP models—TeCoA and Interpretability—by averaging their embeddings within the gradual generation framework. This leverages their complementary strengths.
Figure~\ref{fig:two_model} shows that the combined setup yields clearer, more structured, and better-aligned images than either model alone. While improvements are modest, they are consistent across prompts, showing that combining robust CLIP models can enhance the generation process.

\subsection{Optimization Over Input Noise}
\begin{figure}[t]
\centering
\begin{tabular}{c c c c c c}
    \textbf{ViT-B/16} & \textbf{ViT-B/32} & \textbf{TeCoA} & 
    \textbf{Interpretability} \\
    \includegraphics[width=0.19\linewidth]{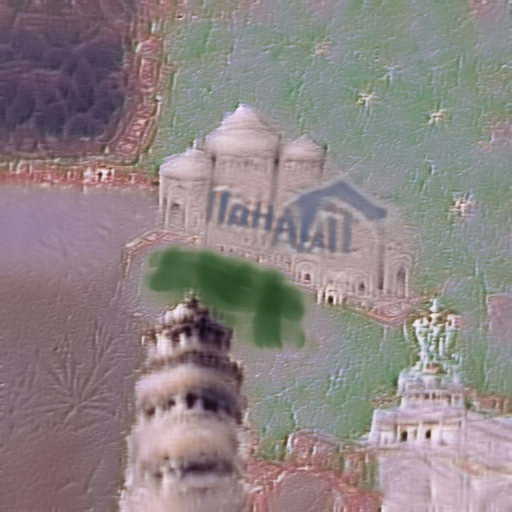} &
    \includegraphics[width=0.19\linewidth]{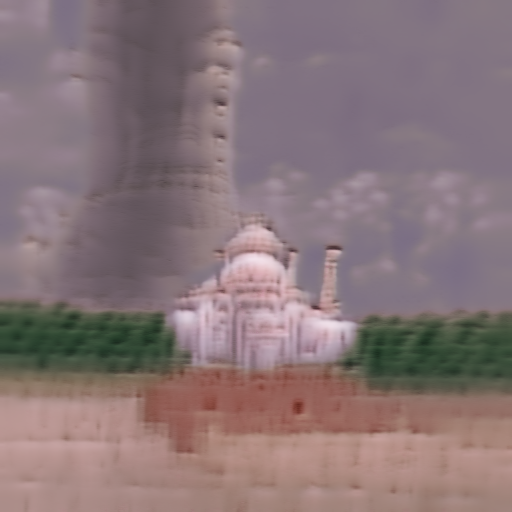} &
    \includegraphics[width=0.19\linewidth]{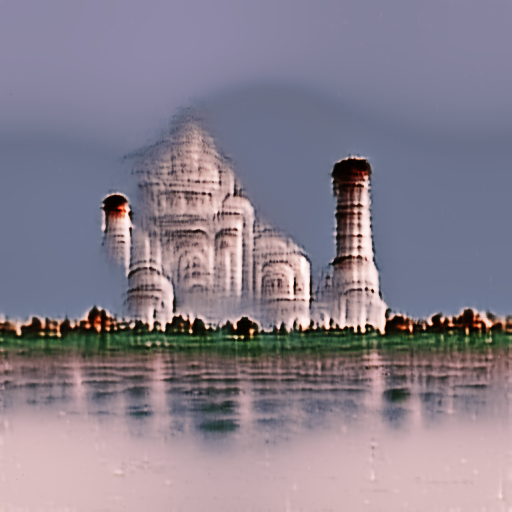} &
    \includegraphics[width=0.19\linewidth]{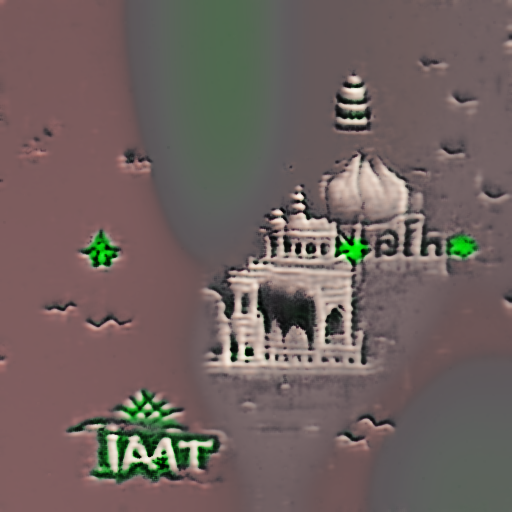} \\
\end{tabular}
\caption{Generated images with input noise optimization.}
\label{fig:input_noise}
\end{figure}

We test optimizing the input noise alongside the U-Net weights to potentially improve alignment and image quality. Figure~\ref{fig:input_noise} shows no clear benefit; outputs remain visually and semantically similar to those generated with fixed noise. This suggests that in our CLIP-intensive DIP setup, the U-Net's internal parameter optimization is the dominant factor.

\subsection{Prompt Formulation}
\begin{figure}[t]
  \centering
  \setlength{\tabcolsep}{1.5pt}   
  \renewcommand{\arraystretch}{1.0} 
  \scriptsize

  \begin{tabular}{lcccc} 
    & \multicolumn{4}{c}{\textbf{Models}} \\
    \textbf{Prompt} &
      \textbf{ViT-B/16} &
      \textbf{ViT-B/32} &
      \textbf{TeCoA} &
      \textbf{Interpretability} \\ \hline

    \shortstack[l]{High-res photo of\\the Taj Mahal on a clear day} &
      \includegraphics[width=0.14\columnwidth]{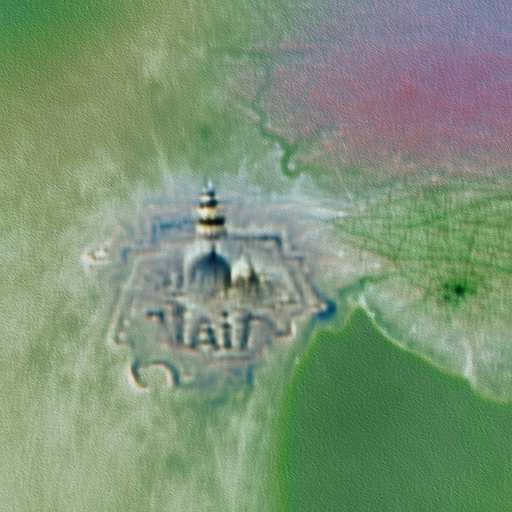} &
      \includegraphics[width=0.14\columnwidth]{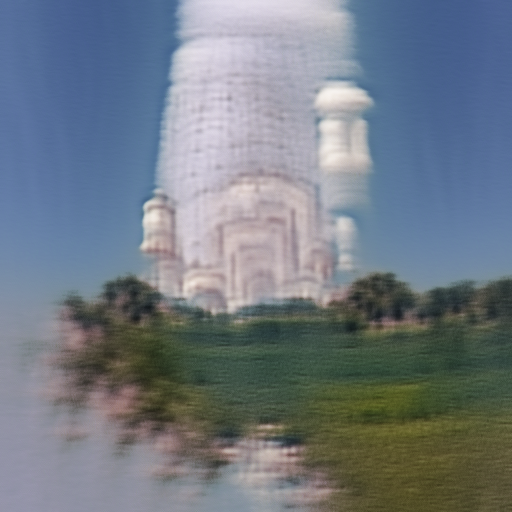} &
      \includegraphics[width=0.14\columnwidth]{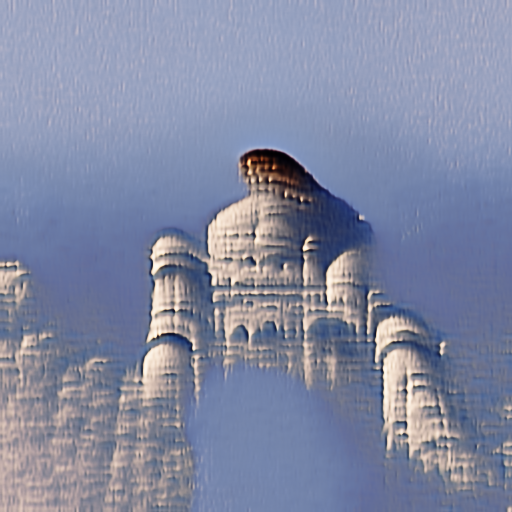} &
      \includegraphics[width=0.14\columnwidth]{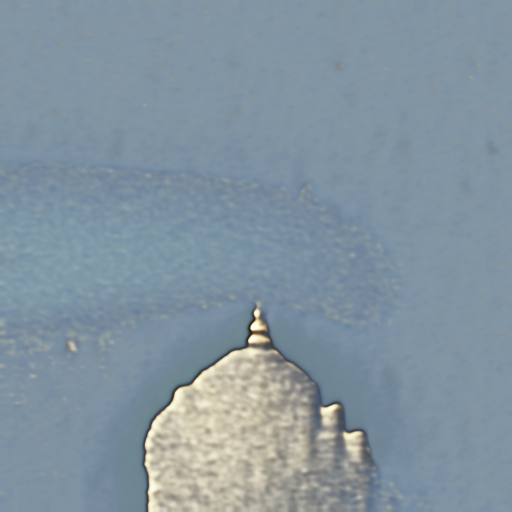} \\

    \shortstack[l]{Photorealistic view\\of the Taj Mahal} &
      \includegraphics[width=0.14\columnwidth]{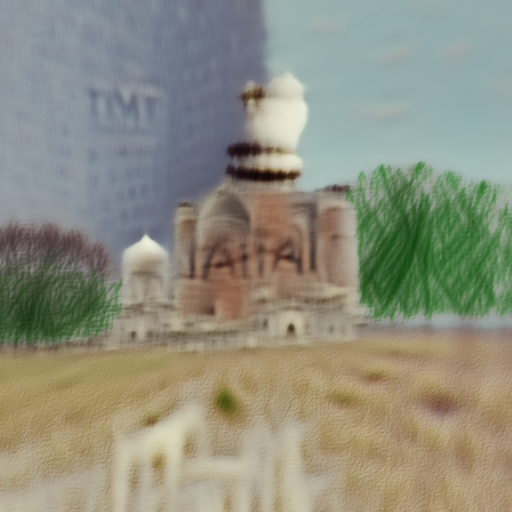} &
      \includegraphics[width=0.14\columnwidth]{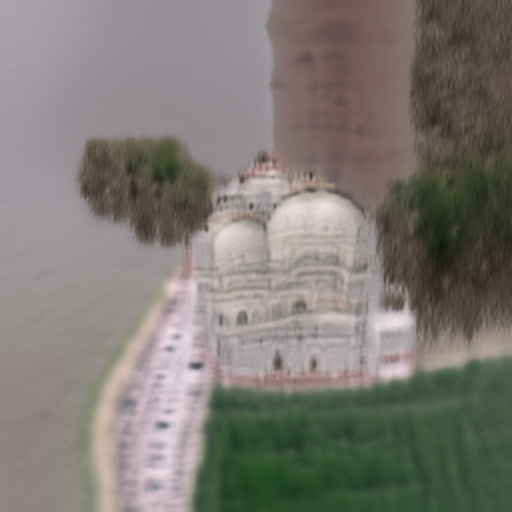} &
      \includegraphics[width=0.14\columnwidth]{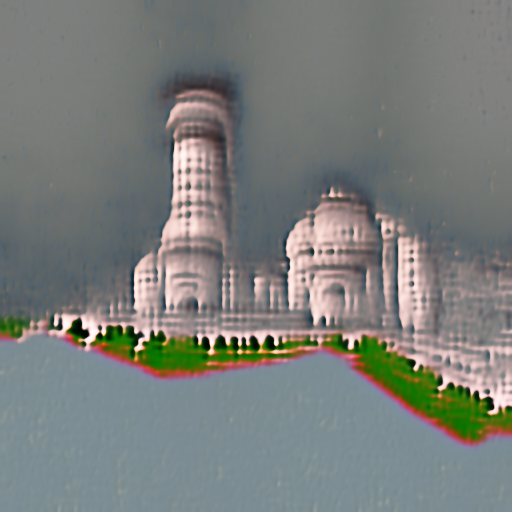} &
      \includegraphics[width=0.14\columnwidth]{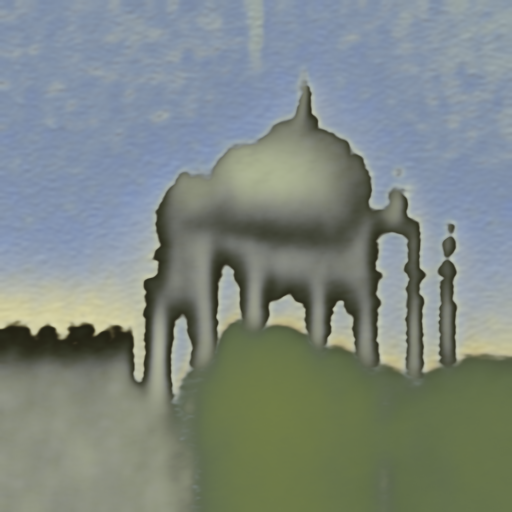} \\

    \shortstack[l]{Realistic image\\of the Taj Mahal} &
      \includegraphics[width=0.14\columnwidth]{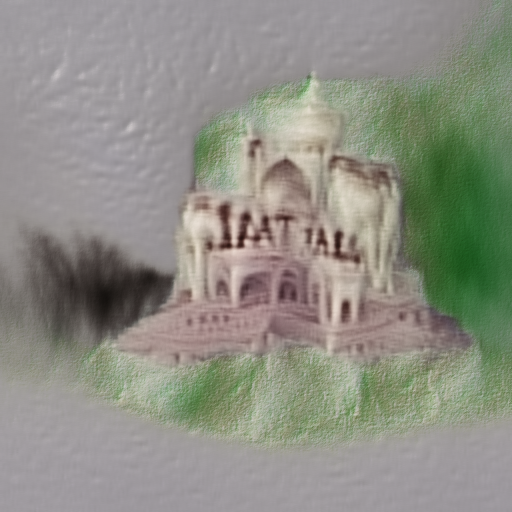} &
      \includegraphics[width=0.14\columnwidth]{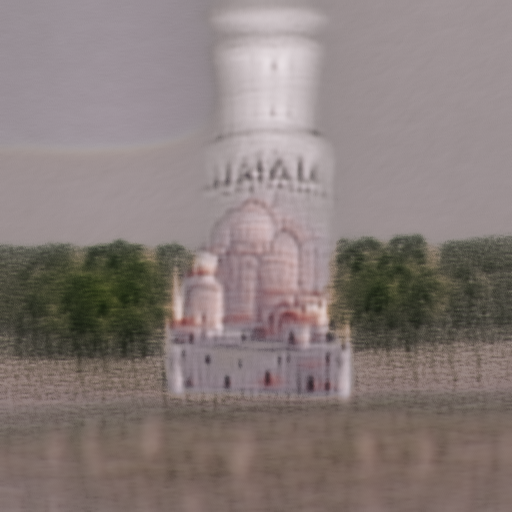} &
      \includegraphics[width=0.14\columnwidth]{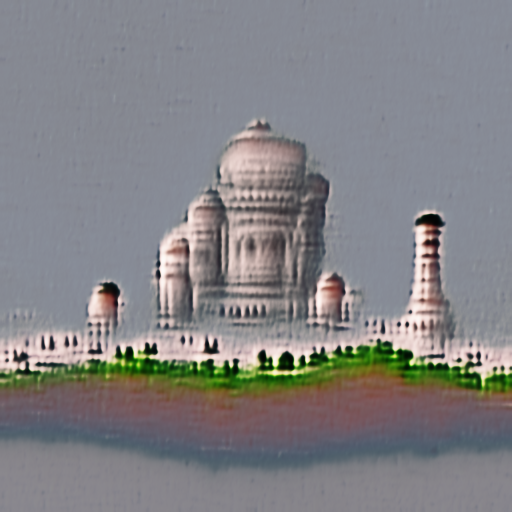} &
      \includegraphics[width=0.14\columnwidth]{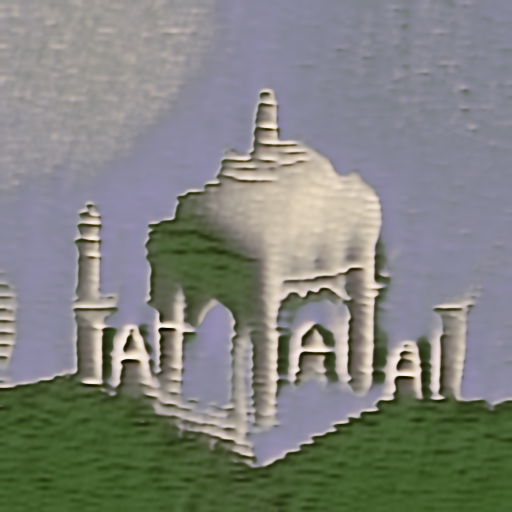} \\

    \shortstack[l]{Travel photo of the Taj\\Mahal taken with a DSLR} &
      \includegraphics[width=0.14\columnwidth]{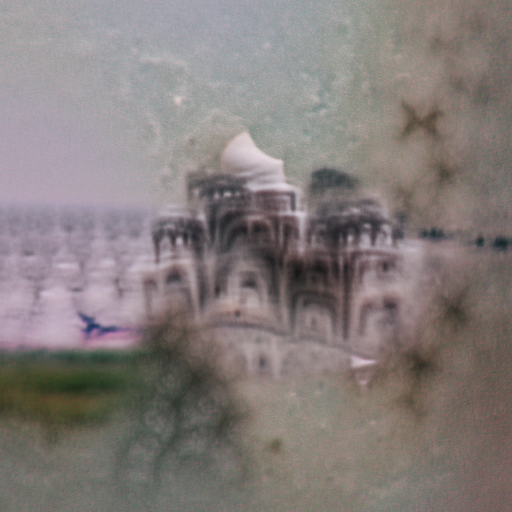} &
      \includegraphics[width=0.14\columnwidth]{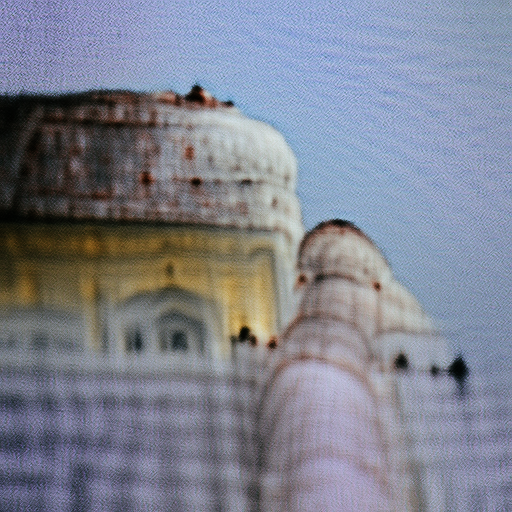} &
      \includegraphics[width=0.14\columnwidth]{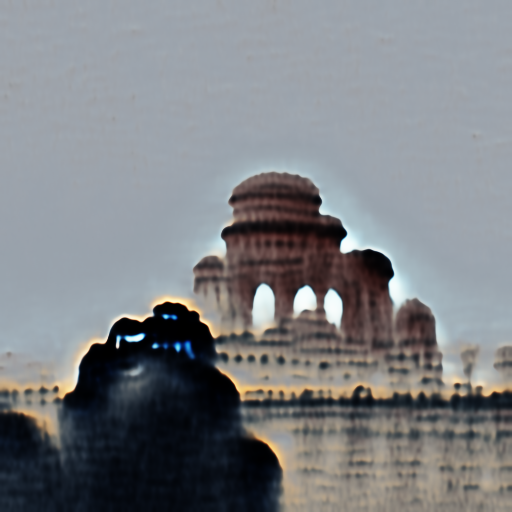} &
      \includegraphics[width=0.14\columnwidth]{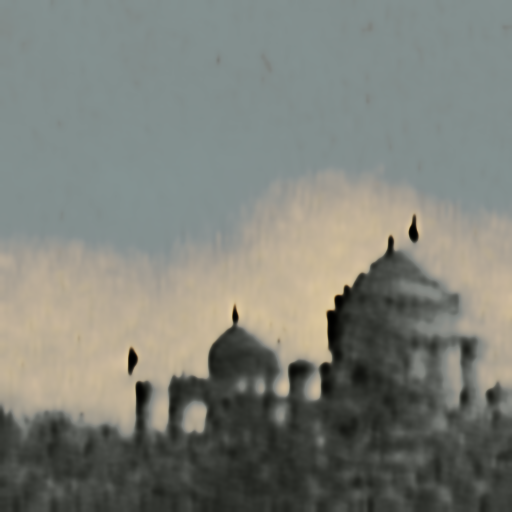} \\

    \shortstack[l]{Taj Mahal in 4K\\ultra-realistic detail} &
      \includegraphics[width=0.14\columnwidth]{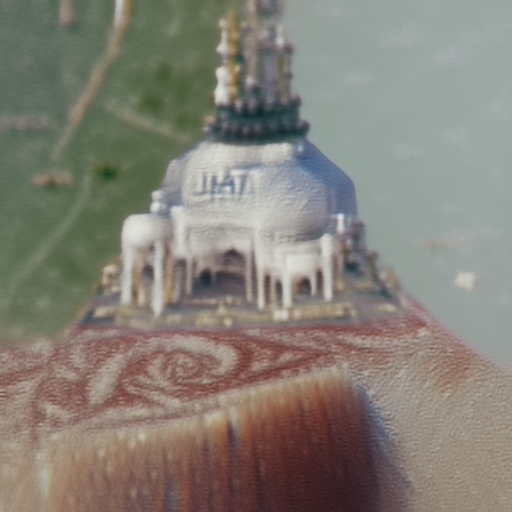} &
      \includegraphics[width=0.14\columnwidth]{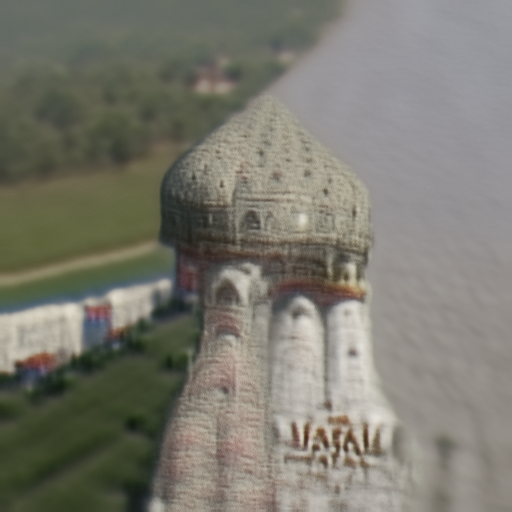} &
      \includegraphics[width=0.14\columnwidth]{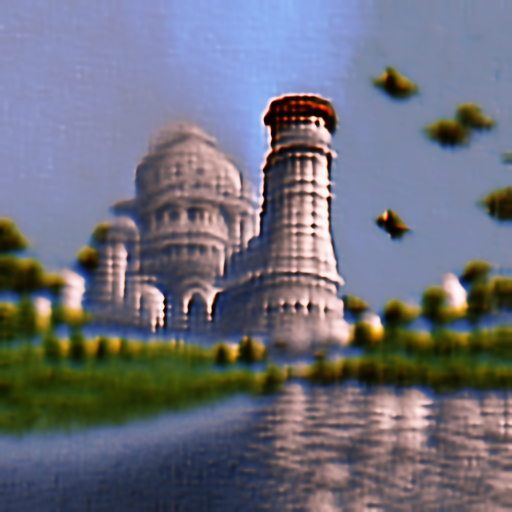} &
      \includegraphics[width=0.14\columnwidth]{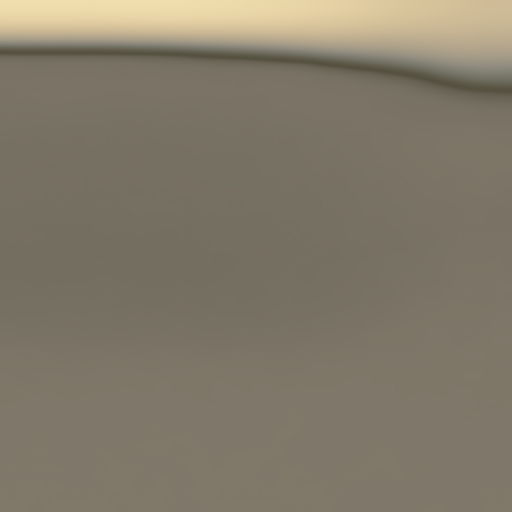} \\
  \end{tabular}

  \caption{Generated images with different text prompts.}
  \label{fig:texts}
\end{figure}

We study how prompt phrasing affects image generation. Using variations describing the same concept-e.g., the Taj Mahal-with terms like “realistic,” “photorealistic,” or “4K detail” (Figure~\ref{fig:texts}), we find that different prompts produce noticeably different compositions and clarity. This highlights that prompt design strongly influences the quality and semantic fidelity of generated images.

\begin{figure}[t]
\centering
\begin{tabular}{c c c c c c}
    \textbf{ViT-B/16} & \textbf{ViT-B/32} & \textbf{TeCoA} & 
    \textbf{Interpretability} \\
    \includegraphics[width=0.09\textwidth]{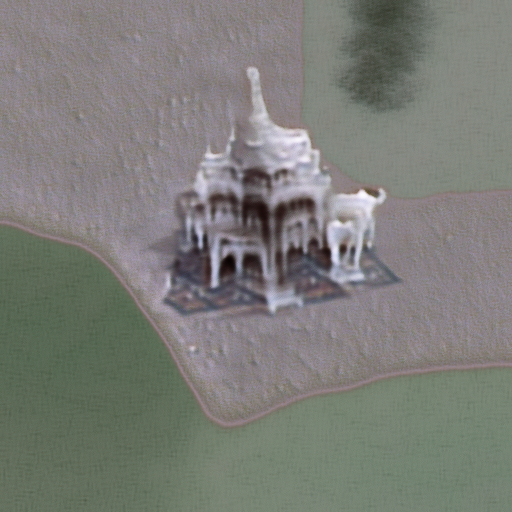} &
    \includegraphics[width=0.09\textwidth]{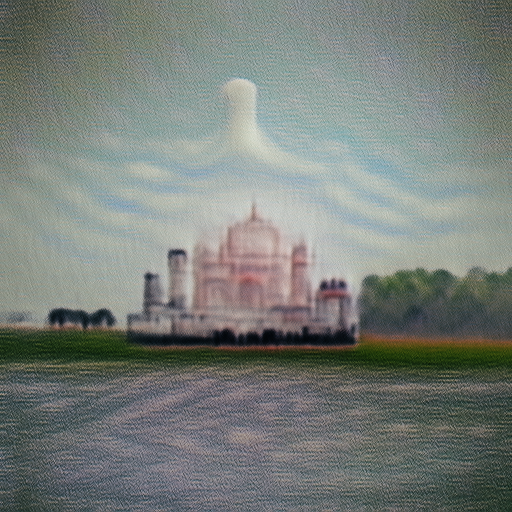} &
    \includegraphics[width=0.09\textwidth]{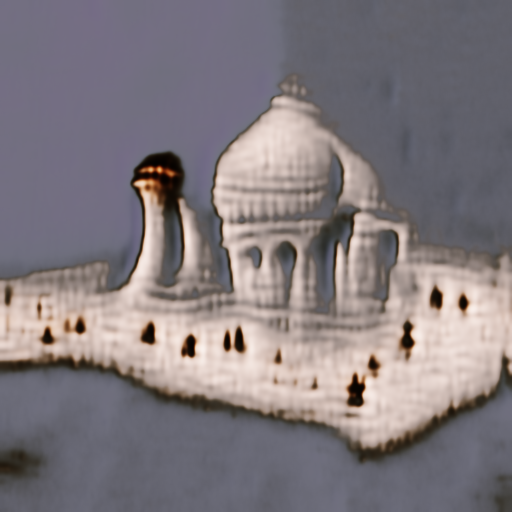} &
    \includegraphics[width=0.09\textwidth]{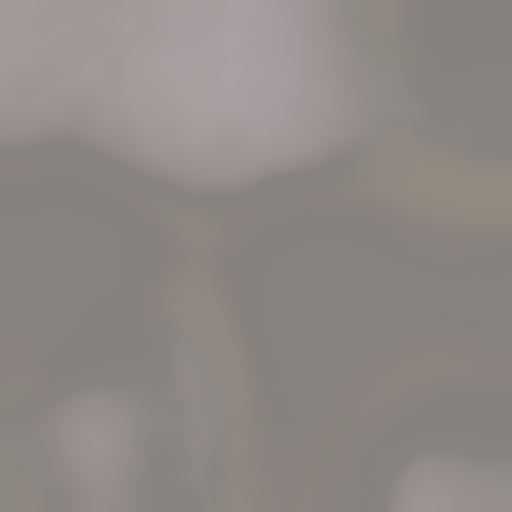} \\
\end{tabular}
\caption{Generated images with negative prompt.}
\label{fig:negative_prompt}
\end{figure}

\subsection{Negative Prompt Loss for Text Suppression}
To reduce unwanted textual artifacts, we added a negative loss term that pushes the embedding away from “An image with text.” As shown in Figure~\ref{fig:negative_prompt}, this effectively removes embedded text while preserving alignment with the target prompt, demonstrating a simple yet effective way to discourage undesired visual features purely through CLIP guidance. Yet, notice that for the interpretability model, the negative prompt destroys the generated image.

\section{Conclusion}
In this work, we investigated the generative capabilities of CLIP, focusing on how far text-guided image generation can be pushed without diffusion models, using DIP. We demonstrated that robust CLIP models (Interpretability and TeCoA) produce sharper, more semantically aligned images than non-robust variants. Use of cropping and augmentation significantly improved results, particularly for robust models. Gradual generation and combining robust embeddings provide further gains in image quality. While optimizing input noise offered little benefit, prompt design proved highly influential. Our findings highlight the critical importance of CLIP's intrinsic robustness, augmentation strategies, and careful prompt design in CLIP-guided image generation. Though performance remains below modern diffusion-based methods, this work exhibits the limits and nuances of a CLIP-only based generative pipeline, laying groundwork for future works in this domain.

\vfill\pagebreak

\bibliographystyle{IEEEbib}
\bibliography{strings,refs}

\end{document}